\documentclass[11pt]{article}
\usepackage{amsmath,amssymb,color,graphics,epsfig,cite,mathrsfs}

\def\baselinestretch{1.4}
\usepackage{amsfonts} 

\usepackage[colorlinks=true,linkcolor=blue,citecolor=blue,
            urlcolor=blue]{hyperref}
\hypersetup{pdftitle={Four-derivative corrections to doubly rotating charged black holes in five-dimensional minimal supergravity},bookmarksnumbered=true}

\newcommand{\be}{\begin{equation}}
\newcommand{\ee}{\end{equation}}
\newcommand{\bea}{\setlength\arraycolsep{2pt} \begin{eqnarray}}
\newcommand{\eea}{\end{eqnarray}}

\def\0{{\sst{(0)}}}
\def\1{{\sst{(1)}}}
\def\2{{\sst{(2)}}}
\def\3{{\sst{(3)}}}
\def\4{{\sst{(4)}}}
\def\5{{\sst{(5)}}}
\def\6{{\sst{(6)}}}
\def\7{{\sst{(7)}}}
\def\8{{\sst{(8)}}}
\def\sst#1{{\scriptscriptstyle #1}}

\usepackage{microtype}
\newcommand{\dd}{\mathrm d}

\newcommand{\eqn}[1]{Eq.~\eqref{#1}}

\allowdisplaybreaks[1]
\AtBeginDocument{\setlength{\jot}{3.6pt}
  \setlength{\abovedisplayskip}{8pt plus 2pt minus 2pt}
  \setlength{\belowdisplayskip}{8pt plus 2pt minus 2pt}
  \setlength{\abovedisplayshortskip}{5pt}
  \setlength{\belowdisplayshortskip}{6pt}
  \medmuskip=3mu \thickmuskip=4mu}

\begin{document}
\begin{center}
{\Large\bfseries Four-derivative corrections to doubly rotating charged black~holes in 5D minimal ungauged supergravity \par}
\vspace{20pt}
 Peng-Ju Hu\({}^{\ast}\)
\vspace{10pt}

{\it Center for Joint Quantum Studies, Department of Physics,\\
School of Science, Tianjin University, Tianjin 300350, China }

\vspace{40pt}
\underline{ABSTRACT}
\end{center}

\noindent
We obtain the four-derivative corrections to the asymptotically flat
Chong-Cvetič-Lü-Pope black hole in 5D minimal ungauged supergravity.
We obtain the corrected metric and gauge potential in closed analytic form on the nonextremal branch, to first order in the four-derivative coupling and with full dependence on the electric charge and both independent angular momenta. The  correction functions in the solution  share a single $\operatorname{arctanh}$ function $\mathcal{K}_0$ and are otherwise rational.
In the zero-charge limit, the metric reduces to the corrected Myers-Perry black hole in Einstein-Gauss-Bonnet gravity. We compute the thermodynamic potentials, Wald entropy and Euclidean on-shell action directly from the corrected solution.
The results satisfy the first law and the quantum statistical relation.
At fixed thermodynamic potentials, the action agrees with the Reall-Santos prediction. Its first-order  correction equals minus the entropy correction at fixed conserved charges.

\par\vfill
\noindent{\footnotesize\({}^{\ast}\)\,\href{mailto:pengjuhu@tju.edu.cn}{\textcolor{black}{pengjuhu@tju.edu.cn}}\par}
\thispagestyle{empty}
\clearpage

\begingroup
\renewcommand{\baselinestretch}{1.08}\normalsize
\hypersetup{linktoc=all}
\let\originalcontentsline\contentsline
\renewcommand{\contentsline}[4]{%
  \originalcontentsline{#1}{\textcolor{black}{#2}}{#3}{#4}}
\pdfbookmark[1]{Contents}{toc}
\tableofcontents
\endgroup

\section{Introduction}\label{sec:intro}

Higher-derivative interactions can change the geometry and thermodynamics
of a black hole. For rotating black holes,
a key challenge is to obtain the corrected metric without assuming slow
rotation. Corrections to the four-dimensional Kerr metric can be expanded in its single rotation parameter~\cite{Cano:2019ore}. In parity-even cubic gravity, the corrected metric is known at arbitrary spin~\cite{Hu:2026ute}. A black hole in five dimensions can rotate in two orthogonal
planes~\cite{Myers:1986un}. Electric charge couples the two rotations
in the equal-charge sector of the Cveti\v c-Youm solution~\cite{CY:1996}.

In the absence of electric charge, the two-derivative solution reduces
to the five-dimensional Myers-Perry black hole. For equal angular
momenta, the enhanced rotational symmetry reduces the field equations
to ordinary differential equations~\cite{Kunz:2006eh}. In Einstein-Gauss-Bonnet (EGB) gravity, Brihaye et al.\ solved the resulting equations numerically~\cite{Brihaye:2010wx}. Ma, Li and L\"u subsequently constructed
the analytic solution to first order in the Gauss-Bonnet
coupling~\cite{Ma:2020xwi}. More recently, Laporte extended the
thermodynamic analysis to next-to-next-to-leading order (NNLO) in the
higher-derivative expansion~\cite{Laporte:2026gnr}.

For two independent angular momenta, the geometry is generically
of cohomogeneity two, which considerably complicates the construction
of the corrected solution. Wu and L\"u obtained the leading
curvature-squared corrections to the thermodynamics of Myers-Perry
black holes with general rotation parameters~\cite{Wu:2024iiz}.
Working to tenth order in the two dimensionless rotation parameters, Ma and L\"u constructed the corrected five-dimensional metric~\cite{Ma:2025vjk}. Their results also
provide an explicit verification of the Reall-Santos method.

For charged black holes, four-dimensional results include corrections to the Kerr-Newman multipole moments~\cite{Ma:2024ulp} and the Kerr-Sen metric~\cite{Hu:2025aji,Hu:2026mmy,Xia:2025lvn}.
In five dimensions, Castro et al.\ derived the entropy corrections for spinning BPS black holes~\cite{Castro:2007ci}.
Four-derivative corrections to the BMPV black hole~\cite{Breckenridge:1996is} have since been obtained in heterotic string theory~\cite{Ruiperez:2026rni} and in the STU model~\cite{Cai:2026sop}.
In minimal gauged supergravity, the corrected near-horizon geometries
of extremal AdS$_5$ black holes have also been studied, including
supersymmetric solutions with unequal angular
momenta~\cite{Cassani:2022lrk,Cano:2024tcr}.

In this work, we consider the more general nonextremal case in
five-dimensional minimal ungauged supergravity. Our two-derivative background is the asymptotically flat limit of the Chong-Cveti\v c-L\"u-Pope
(CCLP) solution~\cite{Chong:2005hr}. We obtain the
corrected metric and gauge potential in closed analytic form. Our solution is perturbative
only in the four-derivative coupling and retains the full dependence
on the electric charge and both angular momenta. The Reall-Santos method gives the leading correction to the Euclidean
action without solving for the corrected fields~\cite{Reall:2019sah}. At fixed temperature, angular velocities and electric potential, the first-order correction to the on-shell action
is therefore obtained by evaluating the four-derivative terms on this unperturbed background. Our solution provides a direct test of earlier Reall-Santos calculations for the CCLP black hole~\cite{Cassani:2022lrk,Ma:2024ynp,Hu:2025ogz}.

The remainder of this paper is organized as follows. In
section~\ref{sec:action}, we introduce the four-derivative action
of five-dimensional minimal ungauged supergravity in the
Einstein-Weyl basis and present the corrected asymptotically
flat CCLP black hole solution to first order in the
higher-derivative coupling, retaining the full dependence on
the electric charge and both rotation parameters. In
section~\ref{sec:thermo}, we investigate the thermodynamics of
the corrected black hole and compute the thermodynamic
potentials, the Wald entropy and the Euclidean on-shell action.
We verify the first law of black hole thermodynamics and the
quantum statistical relation. By performing appropriate
parameter shifts to keep the thermodynamic potentials fixed,
we further demonstrate that our results agree with those
obtained using the Reall-Santos method. In
section~\ref{sec:conclusion}, we summarize our results and
discuss the limitations of the perturbative expansion near
extremality. Appendix~\ref{app:coeff} gives the constants $\kappa_1, \dots,\kappa_5$,
the  kernel $\mathcal{K}_0,\ \mathcal{K}$ and the ten correction functions $F_1, \dots, F_{10}$. In Appendix~\ref{app:mp},
we take the Myers-Perry limit and present the corresponding doubly
rotating solution of five-dimensional vacuum EGB gravity.

\section{The corrected asymptotically flat CCLP black hole}\label{sec:action}
In this section, we first present the four-derivative action of five-dimensional minimal
ungauged supergravity in the Einstein-Weyl basis. We then give the
asymptotically flat charged black hole with two independent angular
momenta~\cite{CY:1996,Chong:2005hr}. 

The supersymmetric completion of the curvature-squared terms can be
formulated off shell~\cite{Hanaki:2006pj,Ozkan:2013uk,Ozkan:2013nwa,Gold:2023dfe,Gold:2023ykx,Gold:2023ymc,Ozkan:2024euj}. Once the auxiliary fields have been eliminated, field redefinitions reduce the number of independent couplings~\cite{Liu:2022sew,Cassani:2022lrk,Gold:2025ttt,Liu:2008kt}.
In minimal ungauged supergravity, only one independent four-derivative coupling remains~\cite{Cai:2026qrr}. Following Refs.~\cite{Ma:2024ynp,Hu:2025ogz,Yu:2026jzt}, we adopt the Einstein-Weyl basis and write the action as
\begin{align}
	I&=\frac{1}{16\pi G_5}
	\int_{\mathcal M}\dd^5x\sqrt{-g}
	\left(\mathcal L_2+c_1\mathcal L_4\right)
	+I_{\mathrm{GHY}}. \label{eq:action}\\
	\mathcal L_2&=
	R-\frac14 F_{\mu\nu}F^{\mu\nu}
	+\frac{1}{12\sqrt3}
	\epsilon^{\mu\nu\rho\sigma\lambda}
	A_\mu F_{\nu\rho}F_{\sigma\lambda},  \cr
	I_{\mathrm{GHY}}&=
	\frac1{8\pi G_5}
	\int_{\partial\mathcal M}\dd^4x\sqrt{-h}
	(K-K_0). \nonumber
\end{align}
Here $G_5$ is Newton's constant, $c_1$ the four-derivative coupling and $F=\dd A$.
We take \mbox{$\epsilon^{01234}=\epsilon^{trx\phi\psi}=-1/\sqrt{-g}$}.
The induced metric has determinant $h$, and $K$ and $K_0$ are the physical
and reference traces of the extrinsic curvature~\cite{Gibbons:1976ue}.

The four-derivative interaction contains five terms
	\begin{align}
		\mathcal L_4={}&
		C_{\mu\nu\rho\sigma}C^{\mu\nu\rho\sigma}
		-\frac12 C_{\mu\nu\rho\sigma}F^{\mu\nu}F^{\rho\sigma}
		+\frac{13}{96}(F_{\mu\nu}F^{\mu\nu})^2\cr
		&-\frac{13}{24}
		F_{\mu\nu}F^{\nu\rho}F_{\rho\sigma}F^{\sigma\mu}
		+\frac{1}{2\sqrt3}
		\epsilon^{\mu\nu\rho\sigma\lambda}
		A_\mu C_{\nu\rho}{}^{\alpha\beta}
		C_{\sigma\lambda\alpha\beta},
		\label{eq:L4}
	\end{align}
where $C_{\mu\nu\rho\sigma}$ is the Weyl tensor. With the asymptotic boundary conditions used here, the additional
four-derivative surface terms vanish as the boundary is taken to
infinity~\cite{Ma:2024ynp,Ma:2023qqj}. Reversing the sign of $\epsilon$ in both Chern-Simons terms
reproduces the signs in Eqs.~\href{https://arxiv.org/pdf/2611.04373\#page=5}{(2.2)}
and~\href{https://arxiv.org/pdf/2611.04373\#page=16}{(5.1)}
of Ref.~\cite{Yu:2026jzt}. With $x=\cos\theta\in[0,1]$ ($0\leq\theta\leq\pi/2$) and $\phi,\psi$ of period
$2\pi$, the corrected metric and gauge potential read
\begin{equation}\label{eq:metric}
\dd s^2=-\dd t^2+\Sigma_g
\left(
\frac{r^2\dd r^2}{\Delta_g}
+\frac{\dd x^2}{1-x^2}
+(1-x^2)\dd \phi^2+x^2\dd \psi^2
\right)
+\mathbf P^{\mathsf T}\mathbf H\mathbf P,\quad
A=-\sqrt3\,\mathbf A^{\mathsf T}\mathbf P.
\end{equation}
We keep terms through first order in $c_1$ throughout, 
\begin{equation}\label{eq:expansion}
\Sigma_g=\Sigma+c_1\Sigma_1,\quad
\Delta_g=\Delta+c_1\Delta_1, \quad 
\mathbf H=\mathbf H_0+c_1\mathbf H_1,\quad
\mathbf A=\mathbf A_0+c_1\mathbf A_1,
\end{equation}
where
\begin{align}
		\Sigma&=r^2+a^2x^2+b^2(1-x^2), \quad
		 \Delta=(r^2+a^2)(r^2+b^2)+q(q+2ab)-2mr^2,\cr
			\Sigma_1&=\frac43\Big(
			F_1+\frac{(a^2-b^2)(2x^2-1)}{2m}\kappa_3
			\Big),\quad
			\Delta_1
			=\frac{4m}{3}\kappa_5
			+\frac{8\Delta}{m}
			\Big(
			\frac{m^2-q^2}{\Sigma^2}
			+\frac{3mq^2}{\Sigma^3}
			\Big). \cr
			\omega&=a(1-x^2)\dd \phi+bx^2\dd \psi, \quad
			\nu=b(1-x^2)\dd \phi+ax^2\dd \psi. \label{eq:bg} 
\end{align}
The column of 1-forms is
\begin{equation}
\mathbf P=(\frac{\dd t-\omega}{\Sigma},\ \omega,\ \nu)^{\mathsf T}. \label{eq:P}
\end{equation}
The two-derivative fields are specified by~\cite{CY:1996,Chong:2005hr}
\begin{equation}\label{eq:seed}
\mathbf H_0=
\begin{pmatrix}
2m\Sigma-q^2&0&-q\\
0&1&0\\
-q&0&-1
\end{pmatrix},
\qquad
\mathbf A_0=
\begin{pmatrix}
q\\0\\0
\end{pmatrix}.
\end{equation}
The four-derivative corrections have the same tensor structure
\begin{equation}\label{eq:deform}
\mathbf H_1=
\begin{pmatrix}
H_{11}&H_{12}&H_{13}\\
H_{12}&H_{22}&H_{23}\\
H_{13}&H_{23}&H_{33}
\end{pmatrix},
\qquad
\mathbf A_1=
\begin{pmatrix}
A_1\\A_2\\A_3
\end{pmatrix}.
\end{equation}
We denote the unperturbed outer and inner horizon radii by $r_+$ and $r_-$.
The equation $\Delta(r_+)=0$ gives
\begin{equation}\label{eq:roots}
W=(r_+^2+a^2)(r_+^2+b^2),\qquad
 m=\frac{W+q(q+2ab)}{2r_+^2},\qquad r_-^2=\frac{(q+ab)^2}{r_+^2}.
\end{equation}
The corrected horizon radii are  given by  \(\Delta_g=0\)
\begin{equation}\label{eq:h2}
	r_{h,\pm}^{\,2}=r_\pm^2
	\mp\frac{4mc_1\kappa_5}{3(r_+^2-r_-^2)}
	+\mathcal O(c_1^2),\qquad
	r_{h,\pm}=r_\pm
	\mp\frac{2mc_1\kappa_5}{3r_\pm(r_+^2-r_-^2)}
	+\mathcal O(c_1^2).
\end{equation}
We restrict our attention to the outer horizon. 

The six independent components of the symmetric matrix $\mathbf H_1$ are
\begin{equation}\label{eq:direct}
\begin{aligned}
 H_{11}&=\frac{4m}{3}F_9-2qA_1,&
 H_{12}&=\frac43 F_2-qA_2,\\[2pt]
 H_{13}&=\frac43F_{10}-A_1-qA_3,&
 H_{22}&=\frac4{3m}(F_3+\kappa_3),\\[2pt]
 H_{23}&=\frac4{3m}F_4-A_2,&
 H_{33}&=\frac4{3m}(F_5-\kappa_3)-2A_3.
\end{aligned}
\end{equation}
The correction to the gauge potential has components
\begin{equation}\label{eq:gauge}
\begin{aligned}
 A_1&=\frac{4m}{3\Sigma}\Big(
 F_6-\frac{2q(m^2-q^2)}{mW}
 +\frac{(a^2-b^2)(2x^2-1)}{2m^2}
 \left(q\kappa_4+2(m^2-q^2)\kappa_1\right)\Big),\\[2pt]
 A_2&=\frac4{3\Sigma}\big(F_7+\frac{m^2-q^2}{m}\kappa_1\big),\qquad
 A_3=\frac4{3\Sigma}\left(F_8+(m^2-q^2)\kappa_2\right).
\end{aligned}
\end{equation}
where appendix~\ref{app:coeff} gives the five constants $\kappa_1,\ldots,\kappa_5$
and the ten functions $F_1,\ldots,F_{10}$. These functions can be expressed in terms of rational functions of $r$ and $x$ and a single $\operatorname{arctanh}$ function $\mathcal{K}_0$ defined in Eq.~\eqref{eq:Kernel0}. Taking the extremal limit of the corrected solution at fixed \(r>r_e\), we find that the corrections to the metric and the Kretschmann scalar diverge logarithmically as \(r\to r_e^+\), where \(r_e\) denotes the corrected extremal horizon radius. Studies of extremal horizon regularity~\cite{HorowitzSantos:2025,Mao:2023qxq} include Kerr and Kerr-Newman black holes~\cite{Horowitz:2024KN,Hu:2026mmy,Horowitz:2023xyl} as well as charged black holes with equal spins in odd dimensions~\cite{Mao:2025nrp}.

\section{The corrected thermodynamics and on-shell action}\label{sec:thermo}
In this section, we compute the thermodynamic potentials, the Wald entropy and the Euclidean
on-shell action directly from the corrected solution to first order in $c_1$.
We first work at fixed conserved charges and then shift the black hole
parameters to hold the thermodynamic potentials fixed. This allows a direct
comparison with the Reall-Santos method~\cite{Reall:2019sah}\footnote{Applications of the method include the asymptotically flat CCLP black hole~\cite{Hu:2025ogz}, asymptotically AdS black holes~\cite{Ma:2024ynp,Xiao:2023two,Hu:2023gru,Guo:2025muo,Chen:2025ary,Lu:2026clu} and Taub-NUT geometries~\cite{Chen:2024knw,Chen:2026bky}.}.

The conserved charges are
\begin{equation}\label{eq:charges}
	M=\frac{3\pi m}{4G_5},\quad
	Q=\frac{\sqrt3\pi q}{4G_5},\quad
	J_a=\frac{\pi(2ma+qb)}{4G_5},\quad
	J_b=\frac{\pi(2mb+qa)}{4G_5}.
\end{equation}
Our choice of integration constants leaves all four charges at their two-derivative values~\cite{Hristov:2023cuo}.\footnote{Maxwell and Page charges can differ in the presence of Chern-Simons terms~\cite{Marolf:Page,Cassani:2023vsa}. Five-dimensional black rings illustrate the gauge dependence of the Page charge~\cite{Hanaki:2007mb}. Azeyanagi et al.\ gave a covariant construction of the differential Noether charge~\cite{Azeyanagi:2014sna}.} The null generator of the corrected horizon is
$\xi=\partial_t+\Omega_a\partial_\phi+\Omega_b\partial_\psi$.
The angular velocities are determined by requiring the horizon generator to be orthogonal to both rotational Killing vectors on the corrected outer horizon, and the temperature and electric potential are
\begin{equation}\label{eq:thDefinitions}
	T=\frac{\kappa_{\rm surf}}{2\pi},\qquad
	\kappa_{\rm surf}^2=-\frac12
	(\nabla_\mu\xi_\nu)(\nabla^\mu\xi^\nu)\big|_{r_{h,+}},
	\qquad
	\Phi=\xi^\mu A_\mu\big|_{r_{h,+}}^{\infty}.
\end{equation}
Evaluating these expressions at the shifted horizon gives
\begin{align}
T&=\frac{W\bigl(r_+^4-(ab+q)^2\bigr)}
	{2\pi r_+\bigl(W(W+abq)+4c_1r_+^2D_0\bigr)},\quad  \Phi=\sqrt{3}r_+^2
	\frac{qW+4c_1D_q}{W(W+abq)+4c_1r_+^2D_0}, \cr
	 \Omega_a&=\frac{W\bigl(a(r_+^2+b^2)+bq\bigr)+4c_1r_+^2D_a}
	{W(W+abq)+4c_1r_+^2D_0},\quad \Omega_b=\frac{W\bigl(b(r_+^2+a^2)+aq\bigr)+4c_1r_+^2D_b}
	{W(W+abq)+4c_1r_+^2D_0},
	\label{eq:thermo}
\end{align}
where $W=(r_+^2+a^2)(r_+^2+b^2)$. We expand these expressions to
first order in $c_1$. The four coefficients $D_a$, $D_b$, $D_0$ and $D_q$ are
\begin{align}\label{eq:thD}
 D_a&=\frac{(2ma-qb)U-(2mb-qa)V}{4m^2-q^2},\quad  D_b=\frac{(2mb-qa)U-(2ma-qb)V}{4m^2-q^2}, \cr
 	D_0&=\frac{\mathcal P+3(a^2+b^2)U-6abV+6qD_q}{6m},\cr
 	D_q&=\frac13\Big(
 	\frac{4q\bigl(r_+^4-(ab+q)^2\bigr)}{r_+^2}
 	-2ab\big(4m+\frac{\mathcal P}{W}\big)-V-bD_a-aD_b\cr
 	&-\frac{ab+q}{r_+^2}
 	\bigl(2m(2r_+^2+a^2+b^2)-m^2-3q^2\bigr)\Big),
\end{align}
where $U$, $V$ and $\mathcal P$ are given by
\begingroup\interdisplaylinepenalty=10000
\begin{align}
U&=16m(2m-a^2-b^2)-4q^2
  -\frac{2q(ab+q)}{r_+^4-(ab+q)^2}
   \Bigl(3m^2-q^2-\frac{4m(ab+q)^2}{r_+^2}\Bigr)\notag\\
&\quad{}+\frac{8(ab+q)^2(2m^2-q^2)}{r_+^4-(ab+q)^2}
  -\frac{r_+^2\mathcal P}{r_+^4-(ab+q)^2}
   \Bigl(\frac{r_+^4+3(ab+q)^2}{r_+^4-(ab+q)^2}
   +\frac{4mr_+^2}{W}\Bigr),\label{eq:thU}\\[3pt]
V&=\frac{q}{r_+^2}\bigl(m(16r_+^2+6a^2+6b^2-9m)-q^2\bigr)
  +2\mathcal P\Bigl(\frac{q}{W}+\frac{ab+q}{r_+^4-(ab+q)^2}\Bigr)\notag\\
&\quad{}-\frac{ab+q}{r_+^2}\bigl(U+16m(2r_+^2+a^2+b^2-m)-4q^2\bigr),\label{eq:thV}\\[3pt]
\mathcal P&=2m\bigl(m(2r_+^2+a^2+b^2-m)-2W\bigr)\notag\\
&\quad{}+\Bigl(2r_+^2-\frac{(ab+q)(2ab+q)}{r_+^2}\Bigr)
   \bigl(2m(2r_+^2+a^2+b^2)-m^2-q^2\bigr).\label{eq:thP}
\end{align}
\endgroup

The entropy correction comes from the change in the horizon area and the
explicit curvature dependence of $\mathcal L_4$. The Wald entropy
formula~\cite{Wald:1993nt,Iyer:1994ys,Cassani:2023vsa} gives
\begin{equation}\label{eq:thWald}
S=-\frac{1}{8G_5}\int_{\mathcal H}\dd^3x\sqrt{\gamma}\,
\frac{\partial(\mathcal L_2+c_1\mathcal L_4)}
{\partial R_{\mu\nu\rho\sigma}}\,
\epsilon_{\mu\nu}\epsilon_{\rho\sigma},
\end{equation}
where $\gamma$ is the determinant of the induced metric on the horizon
cross section and $\epsilon_{\mu\nu}$ is its binormal, normalized by
$\epsilon_{\mu\nu}\epsilon^{\mu\nu}=-2$. Evaluating \eqn{eq:thWald}, we obtain
\begin{equation}\label{eq:thS}
S=\frac{\pi^2}{2G_5r_+}\Bigl(
W+abq+
\frac{4c_1r_+^4\mathcal P}{W\bigl(r_+^4-(ab+q)^2\bigr)}
\Bigr).
\end{equation}
We have verified the first law
\begin{equation}\label{eq:thFirst}
\dd M=T\dd S+\Omega_a\dd J_a+\Omega_b\dd J_b+\Phi\dd Q+\mathcal{O}(c_1^2).
\end{equation}

To evaluate the Euclidean on-shell action, we choose a gauge that is regular at the outer horizon~\cite{Cassani:2023vsa} by shifting \(A\rightarrow A+\Phi\,\mathrm dt\), such that
\begin{equation}\label{eq:regularGauge}
	\xi^\mu A_{\mu}|_{r_{h,+}}=0.
\end{equation}
Substituting the corrected solution in \eqn{eq:metric} into the action in \eqn{eq:action}, we obtain
\begin{equation}\label{eq:thAction}
I_E(M,Q,J_a,J_b)=\frac{\pi^2r_+}{2G_5}
\frac{m(W+abq)-q^2r_+^2}{r_+^4-(ab+q)^2}
+\frac{\pi^2c_1r_+^3\bigl((a^2+b^2)U-2abV-\mathcal P\bigr)}
{G_5W\bigl(r_+^4-(ab+q)^2\bigr)}.
\end{equation}
The resulting action satisfies the quantum statistical relation
\begin{equation}\label{eq:thQSR}
   T I_E= G,\quad G=M-T S-\Phi Q-\Omega_a J_a-\Omega_b J_b.
\end{equation}
The boundary conditions on the Euclidean fields select the thermodynamic ensemble~\cite{Ma:2026cej}.
At fixed conserved charges, the temperature, angular velocities and electric potential all receive corrections. The Reall-Santos calculation holds these four quantities fixed~\cite{Reall:2019sah}. We therefore shift the parameters in \eqn{eq:thAction} according to
\begin{align}\label{eq:thShift}
r_+\rightarrow r_++c_1\delta r_+,\quad
q\rightarrow q+c_1\delta q,\quad
a\rightarrow a+c_1\delta a,\quad
b\rightarrow b+c_1\delta b.
\end{align}
Requiring the four thermodynamic potentials to retain their two-derivative
values gives
\begin{align}
	\delta r_+&=\frac{r_+}{r_+^4-(ab+q)^2}
	\bigl[r_+^2\delta m-(ab+q)\delta q
	-\bigl(a(r_+^2+b^2)+bq\bigr)\delta a-\bigl(b(r_+^2+a^2)+aq\bigr)\delta b\bigr],\cr
\delta q&=\frac{4r_+^2\bigl[(W+abq)\bigl(q(2D_0-aD_a-bD_b)-2mD_q\bigr)
  -qr_+^2\mathcal P\bigr]}
  {W\bigl[4r_+^4(m^2-q^2)+q^2\bigl(r_+^4-(ab+q)^2\bigr)\bigr]},\cr
\delta a\pm\delta b&=\frac{(a\pm b)(\delta m\mp\delta q)}{2(m\mp q)}
  -\frac{2\bigl(r_+^2\mp(ab+q)\bigr)^2(D_a\pm D_b)}
  {W(m\mp q)\bigl(r_+^2\pm(ab+q)\bigr)}.
\label{eq:thShiftr}
\end{align}
Here $\delta m=\frac{r_+^2}{W+abq}\bigl(q\delta q-\frac{4\mathcal P}{3W}\bigr)$
denotes the induced shift in the mass parameter. After the parameter shift, the Euclidean on-shell action at fixed thermodynamic potentials takes the form
\begin{align}\label{eq:thFixedI}
I_E(T_0,\Omega_{a,0},\Omega_{b,0},\Phi_0)
=\frac{\pi^2r_+}{2G_5\bigl(r_+^4-(ab+q)^2\bigr)}\times\Bigl(m(W+abq)-q^2r_+^2
-\frac{4c_1r_+^2\mathcal P}{W}\Bigr).
\end{align}
Here the subscript \(0\) denotes the corresponding two-derivative quantities.
Comparing Eqs.~\eqref{eq:thS} and~\eqref{eq:thFixedI}, we find that, for the same unperturbed black hole, the correction to the Euclidean action at fixed thermodynamic potentials is precisely the negative of the entropy correction at fixed conserved charges, in agreement with Refs.~\cite{Reall:2019sah,Ma:2023qqj}. To compare with
Eq.~\href{https://arxiv.org/pdf/2505.22726\#page=29}{(6.14)}
of Ref.~\cite{Hu:2025ogz}, set $r_0=r_+$, $d_1=c_1$, $G_N=G_5$ and $\sigma=1$.
The corrected solution thus reproduces the Reall-Santos result without
expanding in the electric charge or either rotation parameter.

\linespread{1.2}\selectfont
\section{Conclusions}\label{sec:conclusion}

We have obtained the four-derivative corrections to the asymptotically flat
CCLP black hole in closed form, retaining the full dependence on the
charge and both angular momenta.  In the rotating Myers-Perry limit,
the mixed gauge-gravitational Chern-Simons interaction sources an
electromagnetic field even at zero charge (see Appendix~\ref{app:mpGauge}). Our direct calculation confirms the Reall-Santos result and shows that the action correction at fixed
thermodynamic potentials is the negative of the entropy correction at fixed conserved charges.

Several directions for future investigation arise from our results. We could use our  next-to-leading-order (NLO) solution to gain insight into the effective theory and black hole thermodynamics at NNLO~\cite{Ma:2023qqj,Laporte:2026gnr}. Another important question concerns the extremal limit, where the perturbative expansion employed in this work becomes nonuniform as the inner and outer horizons coalesce. At equal spin magnitudes, the two-derivative theory admits a BMPV branch and a non-BPS extremal branch~\cite{LindmanHornlund:2010gen}.
Goon and Penco related the shift in the extremality bound to the entropy correction~\cite{Goon:2019faz}. Constructing the extremal solution directly would allow us to compute this shift and study the supersymmetric limit.

Do the four-derivative terms preserve the hidden symmetries~\cite{Kubiznak:2009qi,Wu:2009cn} and the separability of the Hamilton--Jacobi and scalar wave equations~\cite{Davis:2005ys,Davis:2006cs}? Finally, extending the present construction to 5D minimal gauged supergravity would provide an opportunity to investigate the analytic structure and thermodynamics of higher-derivative corrections to charged rotating AdS black holes with two independent angular momenta.

\medskip
\noindent\textbf{Note added:} 
All calculations in a separate search for black hole and black string solutions in four to eleven spacetime dimensions were performed entirely by ChatGPT. The resulting  notes are publicly available
on \href{https://github.com/Sep-sir/black-holes-and-black-strings}{GitHub}. I hope these notes will be useful to others working on related problems.

\linespread{1.3}\selectfont
\section*{Acknowledgements}
\addcontentsline{toc}{section}{Acknowledgements}
I'm  particularly grateful to Yi Pang for insightful discussions and valuable suggestions. The calculations presented herein were performed with the assistance of AI.
The author takes full responsibility for the final scientific content of
the manuscript. PH is supported by the Postdoctoral Fellowship Program
of the China Postdoctoral Science Foundation under Grant~No.~GZC20252203
and by the National Natural Science Foundation of China (NSFC) under
Grant~No.~12547116.

\appendix
\setlength{\abovedisplayskip}{5pt plus 1pt minus 1pt}
\setlength{\belowdisplayskip}{5pt plus 1pt minus 1pt}
\setlength{\abovedisplayshortskip}{4pt}
\setlength{\belowdisplayshortskip}{4pt}
\setlength{\jot}{1pt}
\medmuskip=2.3mu \thickmuskip=4mu
\section{Constants and functions}\label{app:coeff}
\setcounter{equation}{0}
\renewcommand{\theequation}{A.\arabic{equation}}
\renewcommand{\theHequation}{A.\arabic{equation}}

\subsection{Constants $\kappa_1,\dots,\kappa_5$}\label{app:constants}
The constants in the corrected solution are
\begingroup\medmuskip=1.7mu
\begin{align}
\kappa_1&=\frac{q[4r_+^4-(q+2ab)^2]}{W^2}
 -\frac{2(q+2ab)}W-\frac q2\kappa_2.\label{eq:k1}\\[6pt]
\kappa_2&=\frac{4q[2abW+(q+2ab)(m^2-q^2)]-2[q^2+2m(2r_+^2+a^2+b^2-m)][4r_+^4-(q+2ab)^2]}{(4m^2-q^2)W^2}.\label{eq:k2}\\[6pt]
\kappa_3&=q\kappa_1-m^2\kappa_2+2+
 \frac{(m^2-q^2)[(3q+4ab)(q+2ab)-2W]}{W^2}.\label{eq:k3}\\[6pt]
\kappa_4&=q\kappa_1+2m^2\kappa_2
 -\frac{(m^2-q^2)[4W+q(q+2ab)]}{W^2}.\label{eq:k4}\\[6pt]
\begin{split}
 m^2\kappa_5&=5m^2+3q^2+8abq-\frac{(a^2-b^2)^2}{2}\kappa_3
 -(m^2-q^2)[2ab\kappa_1+m(a^2+b^2)\kappa_2]\\
 &\quad{}+[m(a^2+b^2)+q(q+2ab)]\kappa_4
 +\frac{2(m^2-q^2)[2m^2-(3q+4ab)(q+2ab)]}{W},
\end{split}\label{eq:k5}
\end{align}
where $W=(r_+^2+a^2)(r_+^2+b^2)$.
\endgroup

\subsection{The kernels $\mathcal{K}_0,\ \mathcal{K}$ and other functions}\label{app:common}
We define
\begin{equation}\label{eq:ND}
\mathcal N=\frac12\bigl(\frac{r_+^4-(q+ab)^2}{r_+^2}\Sigma
                       +2mr^2-q(q+2ab)\bigr),\quad
 \mathcal D=\mathcal N^2-W\Sigma\bigl(r^2-\frac{(q+ab)^2}{r_+^2}\bigr).
\end{equation}
For $r\geq r_+$, \eqn{eq:ND} gives $\mathcal N>0$ and $\mathcal N^2>\mathcal D$.
Since $\Delta\geq0$, the following identity gives $\mathcal D\geq0$.
\begin{equation}\label{eq:positive}
\mathcal D=\left(\mathcal N+\Delta-\Sigma(r^2-r_-^2)\right)^2
 +(a^2-b^2)^2x^2(1-x^2)\Delta.
\end{equation}
For the case $\mathcal D>0$, we first introduce the  initial kernel to solve the corrected field equations
\begin{equation}
	\mathcal K_0
	=\frac{1}{\sqrt{\mathcal D}}
	\operatorname{arctanh}\left(
	\frac{\sqrt{\mathcal D}}{\mathcal N}\right),
	\label{eq:Kernel0}
\end{equation}
which serves as an auxiliary scalar generating function.
It satisfies an inhomogeneous scalar Poisson equation on the
unperturbed asymptotically flat CCLP background,
\begin{equation}
\nabla_{(0)}^\mu\nabla^{(0)}_\mu\mathcal K_0
=-\frac{4}{\Sigma^3},
	\label{eq:scalarPoisson}
\end{equation}
where $\nabla_{(0)}^\mu$ denotes the  covariant derivative associated with
the unperturbed metric. In our coordinates, this equation takes the form
\begin{equation}
	\big[
	\frac{1}{4r}\partial_r
     (\frac{\Delta}{r}\partial_r)
	+\frac{1}{4x}\partial_x
	\left(x(1-x^2)\partial_x\right)
	\big]\mathcal K_0
	=-\frac{1}{\Sigma^2},\quad \Sigma=r^2+a^2x^2+b^2(1-x^2).
	\label{eq:kernelPDE}
\end{equation}
For convenience, we define a new kernel
\begin{equation}
	\mathcal K
	=\frac{(\mathcal N^2-\mathcal D)^2}{\mathcal D^2}
	\mathcal K_0
	+\frac{\mathcal N(5\mathcal D-3\mathcal N^2)}
	{3\mathcal D^2},
	\label{eq:Kernel}
\end{equation}
which allows us to express the ten correction functions
$F_1,\ldots,F_{10}$ in a more compact form. Related generating functions also appear in four-dimensional rotating black hole solutions~\cite{Li:2026hpw,Hu:2026mmy}. These  functions  $\mathcal K,\ \mathcal V,\ \mathcal Z,\ \mathcal C_i,\ F_i$  in the corrected solution share a single  $\operatorname{arctanh}$ function $\mathcal{K}_0$ and are otherwise rational.
For simplicity, we define two functions, $\mathcal V$ and $\mathcal Z$, and eight scalar combinations,
$\mathcal C_0,\ldots,\mathcal C_7$.
\begin{align}
\mathcal V&=\frac{(m^2-q^2)\Sigma^2}{(\mathcal N^2-\mathcal D)^2}
 \biggl[\Bigl(3\bigl(\mathcal N+\Delta-
       \frac{\mathcal N^2-\mathcal D}{W}\bigr)^2-\mathcal D\Bigr)
       \mathcal K
 +4\bigl(\frac{\mathcal N^2-\mathcal D}{W}
                       -\Delta-\frac{\mathcal N}{3}\bigr)\biggr].\label{eq:V}\\[5pt]
\mathcal Z&=\frac{m^2-q^2}{(\mathcal N^2-\mathcal D)^2}
 \Bigl(\bigl(\mathcal N+\Delta-\frac{\mathcal N^2-\mathcal D}{W}\bigr)
 \bigl(\frac{2\mathcal N}{3}-\mathcal D\mathcal K\bigr)
 -(\mathcal N^2-\mathcal D)\Bigr).\label{eq:Z}\\[5pt]
\mathcal C_0&=\bigl(1-\frac m\Sigma\bigr)\mathcal V
 -\frac{(m^2-q^2)[W+2m(r_+^2+\Sigma-r^2)]}{mW^2\Sigma}.\label{eq:C0}\\[5pt]
\mathcal C_1&=\frac{r^2}{\Sigma}\mathcal V
 -\frac{(m^2-q^2)\Sigma(\Sigma-r^2)\Delta}{(\mathcal N^2-\mathcal D)^2}
 \bigl(2-3(\mathcal N+\Delta-\frac{\mathcal N^2-\mathcal D}{W})
 \mathcal K\bigr).\label{eq:C1}\\[5pt]
\mathcal C_2&=(q+2ab)(\mathcal V-\mathcal C_0)-\frac{mab}{\Sigma}\mathcal V
 -\frac{mab(m^2-q^2)\Sigma\Delta}{(\mathcal N^2-\mathcal D)^2}
 \Bigl(2-3\bigl(\mathcal N+\Delta-\frac{\mathcal N^2-\mathcal D}{W}\bigr)
 \mathcal K\Bigr).\label{eq:C2}\\[5pt]
\mathcal C_3&=-m\mathcal C_0+\frac{m(a^2-b^2)(2x^2-1)}{2\Sigma}
 \Bigl[\mathcal V+\frac{(m^2-q^2)\Sigma^2\Delta}{(\mathcal N^2-\mathcal D)^2}
 \bigl(2-3(\mathcal N+\Delta-\frac{\mathcal N^2-\mathcal D}{W})
 \mathcal K\bigr)\Bigr].\label{eq:C3}\\[5pt]
\mathcal C_4&=\frac m\Sigma\mathcal C_1+
 \frac{(m^2-q^2)(W+2mr_+^2)}{mW^2\Sigma}.\label{eq:C4}\\[5pt]
\mathcal C_5&=\frac m\Sigma\mathcal C_2+
 \frac{m^2-q^2}{mW^2\Sigma}
 \left\{(q+2ab)[W+m(2r_+^2+a^2+b^2)]-2m^2ab\right\}.\label{eq:C5}\\[5pt]
\mathcal C_6&=(\Sigma-r^2)\mathcal C_0
 -\frac{(a^2-b^2)(2x^2-1)}2\mathcal V
 =-\frac{(a^2-b^2)(2x^2-1)}{2}\mathcal C_1
 -\frac{\Sigma-r^2}{m}\mathcal C_3 .\label{eq:C6}\\[5pt]
\begin{split}
 \mathcal C_7&=-2[\Sigma(\Sigma-2m)+q^2]\mathcal Z
 +3(a^2+b^2)\mathcal C_6
 +\frac{(q+2ab)^2(m^2-q^2)}{2m^2}\mathcal V
 +\frac{2q^2(m^2-q^2)}{mW\Sigma}\\
 &\quad{}+\Bigl(3(\Sigma-r^2)+\frac{q(q+2ab)}m\Bigr)
 \Bigl((a^2-b^2)(2x^2-1)\mathcal C_4+
       \frac{2(\Sigma-r^2)}{\Sigma}\mathcal C_3\Bigr)\\
 &\quad{}+\frac{(q+2ab)^2}{2m^2}\Bigl(
 \frac{q^2(m^2-q^2)(a^2-b^2)(2x^2-1)}{W^2\Sigma}
 -\bigl(2m^2-q^2-\frac{mq^2}{\Sigma}\bigr)\mathcal C_0\Bigr).
\end{split}\label{eq:C7}
\end{align}

\subsection{Functions $F_1,\dots,F_{10}$}\label{app:profiles}
As $F_8$ depends on $F_4$ and $F_2$ on both, we evaluate $F_4$ first, then $F_8$ and finally $F_2$.
\begin{align}
\begin{split}
 F_1&=-\mathcal C_7+3(a^2+b^2-m)\mathcal C_6
 -2\Sigma(\Sigma-m)\mathcal Z-\frac{(q+2ab)^2}2\mathcal C_0
 +\frac{10q^2(\Sigma-r^2)}{\Sigma^3}\\
 &\quad{}-\frac{3q}{2m}\left[(a^2-b^2)(2x^2-1)\mathcal C_2+2ab\mathcal C_3\right]
 +\frac{(m^2-q^2)[5m^2+q(q+2ab)-2m(\Sigma-r^2)]}{2m^3\Sigma}\\
 &\quad{}+\frac{2q^2(a^2-b^2)(2x^2-1)}{m^2\Sigma}
 +\frac{2m(m^2+3q^2)(\Sigma-r^2)+(5m^2-q^2)q(q+2ab)+8m^2q^2}{2m^2\Sigma^2}.
\end{split}\label{eq:F1}\\[6pt]
\begin{split}
 F_2&=F_8+\frac qm F_4
 -2[m(a^2+b^2)+q(q+2ab)]\mathcal C_1-(q+4ab)\mathcal C_2\\
 &\quad{}+\frac2m[m(\Sigma-r^2)-q(2q+ab)]\mathcal C_3
 +3[2m(\Sigma-r^2)+q(q+2ab)]\mathcal C_4\\
 &\quad{}+\frac{2[2m^2+q(q+2ab)]}{m\Sigma}
 -\frac{4(\Sigma-r^2)(\Sigma+2m)}{\Sigma^2}
 -\frac{3q^2(2\Sigma-r^2)}{\Sigma^3}.
\end{split}\label{eq:F2}\\[6pt]
F_3&=3m^2\mathcal C_1-3q\mathcal C_2
 -3[2m(\Sigma-r^2)+q(q+2ab)]\mathcal C_4+\frac{6q^2}{m\Sigma}.\label{eq:F3}\\[6pt]
\begin{split}
 F_4&=q\bigl(1+\frac{2r^2}{\Sigma}\bigr)\mathcal C_3
 -[m(q+2ab)+q(a^2+b^2)]\mathcal C_4+\frac{q(q+4ab)}m\mathcal C_5
 +\frac{2q(a^2+b^2)}{m\Sigma}\\
 &\quad{}-\frac q{m^2\Sigma^2}
 \left\{[5m^2+q(q+4ab)](\Sigma+m)+6m^3\right\}
 +\frac{4q(\Sigma-r^2)(\Sigma+2m)}{\Sigma^3}.
\end{split}\label{eq:F4}\\[6pt]
\begin{split}
 F_5&=-F_3+2(q+4ab)\mathcal C_5
 -2[m(a^2+b^2)+q(q+2ab)]\mathcal C_4\\
 &\quad{}+\frac2\Sigma[m(\Sigma-4r^2)+q(q+2ab)]\mathcal C_3
 +\frac{4[m(a^2+b^2)-3m^2-2abq]}{m\Sigma}\\
 &\quad{}-\frac{4[5m^2+q(q+2ab)]}{\Sigma^2}
 +\frac{8m(\Sigma-r^2)(\Sigma+2m)}{\Sigma^3}
 -\frac{18mq^2(\Sigma+r^2)}{\Sigma^4}.
\end{split}\label{eq:F5}\\[6pt]
\begin{split}
 F_6&=\frac qm\mathcal C_7+2(q+2ab)\mathcal C_6+\frac{2ab}{\Sigma}
 +\frac{2q(m^2-q^2)(\Sigma-r^2)}{m^3\Sigma}
 -\frac{7q^3(\Sigma-r^2)}{m\Sigma^3}\\
 &\quad{}+\frac q{2m^4\Sigma}
 \big[m(3m^2+q^2)(a^2+b^2)+q^3(q+2ab)+m^2(3q^2+2abq-16m^2)\big]\\
 &\quad{}+\frac q{2m^3\Sigma^2}
 \bigl[6m(5m^2-q^2)(\Sigma-r^2)+q^2[11m^2+q(q+2ab)]+8m^2abq\bigr].
\end{split}\label{eq:F6}\\[6pt]
\begin{split}
 F_7&=-\frac q{2m}F_3+
 \bigl(\frac m2(q-4ab)-q(a^2+b^2)\bigr)\mathcal C_1
 -\frac{2q(q+ab)}m\mathcal C_2\\
 &\quad{}+\frac{q(\Sigma-r^2)}m\mathcal C_3
 +\frac{q[m^2+2q(q+ab)]}{m^2\Sigma}
 -\frac{2q(\Sigma-r^2)(\Sigma+2m)}{m\Sigma^2}.
\end{split}\label{eq:F7}\\[6pt]
\begin{split}
 F_8&=-\frac q{2m}F_4
 +\frac{q(q+8ab)}2(\mathcal C_1-\mathcal C_4)
 +(q+2ab)\bigl(\mathcal C_2-\frac{q^2}{m^2}\mathcal C_5\bigr)
 +\frac{2(2m^2+q^2)(\Sigma-r^2)}{m\Sigma^2}\\
 &\quad{}+\frac{q(q+2ab)}{2m}\Bigl(
 \bigl(\frac{8r^2}{\Sigma}-3\bigr)\mathcal C_3
 -4(a^2-b^2)(2x^2-1)\mathcal C_4\Bigr)
 +\frac{q(q+2ab)(2m^2+q^2)}{m^2\Sigma^2}\\
 &\quad{}+\frac{2(m^2+2q^2)(\Sigma-r^2)-3q^2(a^2+b^2)}{m^2\Sigma}
 -\frac{4m^4-q^4+2abq(m^2-q^2)}{m^3\Sigma}
 -\frac{3q^2(\Sigma-r^2)}{\Sigma^3}.
\end{split}\label{eq:F8}\\[6pt]
\begin{split}
 F_9&=2\mathcal C_7+\frac{4q(q+2ab)}m\mathcal C_6
 -\frac{4(m^2-q^2)}W
 +\frac{(a^2-b^2)(2x^2-1)}m
 [\kappa_4-(m^2-q^2)\kappa_2]\\
 &\quad{}+\frac{(3m^2+q^2)[m(a^2+b^2)+q(q+2ab)]+2m^2(6q^2-5m^2)}
 {m^3\Sigma}
 -\frac{10abq}{\Sigma^2}\\
 &\quad{}+\frac{q^2}{m^2\Sigma^2}[q(q+2ab)+18m(a^2+b^2)-25m^2]
 +\frac{4q^2(\Sigma-r^2)}{\Sigma^3}\\
 &\quad{}+\frac{2(7m^2-13q^2)(\Sigma-r^2)}{m\Sigma^2}
 +\frac{18q^3}{m\Sigma^3}\bigl(3ab+2q-\frac{qr^2}{\Sigma}\bigr).
\end{split}\label{eq:F9}\\[6pt]
\begin{split}
 F_{10}&=F_7-F_4+\frac q{2m}(F_3+F_5)+mq(\mathcal C_1-\mathcal C_4)
 +\bigl(6q-2ab-\frac{3q(a^2+b^2)}m\bigr)\mathcal C_3\\
 &\quad{}+4(a^2+b^2)\mathcal C_2-8(\Sigma-r^2)\mathcal C_5
 +\frac{2q(q+2ab)}m(\mathcal C_2-\mathcal C_5)
 +\frac{6q(a^2-b^2)(2x^2-1)}{m\Sigma}\\
 &\quad{}+\frac{2q[6m(\Sigma-r^2)+q(q+2ab)]+2m^2(4ab+5q)}{m\Sigma^2}
 +\frac{9q^2}{\Sigma^3}\bigl(3ab+2q-\frac{qr^2}{\Sigma}\bigr).
\end{split}\label{eq:F10}
\end{align}

\linespread{1.4}\selectfont
\setlength{\jot}{2.2pt}
\section{The Myers-Perry limit}\label{app:mp}
\setcounter{equation}{0}
\renewcommand{\theequation}{B.\arabic{equation}}
\renewcommand{\theHequation}{B.\arabic{equation}}

\subsection{The corrected Myers-Perry black hole in EGB gravity}\label{app:mpSolution}

We consider five-dimensional vacuum EGB gravity with bulk action
\begin{equation}\label{eq:mpAction}
 I_{\rm EGB}=\frac{1}{16\pi G_5}\int_{\mathcal M}\dd^5x\,\sqrt{-g}\,
 \left[R+c_1\left(R_{\mu\nu\rho\sigma}R^{\mu\nu\rho\sigma}
 -4R_{\mu\nu}R^{\mu\nu}+R^2\right)\right].
\end{equation}
The Weyl-squared term can be transformed into the Gauss-Bonnet term through a field redefinition of the metric. The metric in \eqn{eq:metric} at $q=0$ gives the corrected Myers-Perry black hole \cite{Myers:1986un} in EGB gravity. We keep $M,J_a,J_b$ fixed and retain the full dependence on $a,b$.
For the equal-spin solution, the single-spin case and the expansion in two spins,
see Refs.~\cite{Ma:2020xwi}, \cite{Konoplya:2020fbx,Kleihaus:2023clx} and~\cite{Ma:2025vjk}, respectively.

Using the one-forms in Eqs.~\eqref{eq:bg} and~\eqref{eq:P}, we write
\begin{align}
 \dd s^2={}&-\dd t^2+
 \frac{r^2(\Sigma_g-8mc_1/\Sigma)}{\Delta+\frac43mc_1\kappa_5}\,\dd r^2
 +\Sigma_g\Bigl(\frac{\dd x^2}{1-x^2}+(1-x^2)\dd\phi^2+x^2\dd\psi^2\Bigr)\notag\\
 &+\mathbf P^{\mathsf T}(\mathbf H_0+c_1\mathbf H_1)\mathbf P,
 \qquad \Sigma_g=\Sigma+c_1\Sigma_1,\label{eq:mpMetric}\\
 \mathbf H_0={}&\operatorname{diag}(2m\Sigma,1,-1),\qquad
 \mathbf H_1=\begin{pmatrix}
 H_{11}&H_{12}&H_{13}\\
 H_{12}&H_{22}&0\\
 H_{13}&0&H_{33}
 \end{pmatrix}.\label{eq:mpMatrices}
\end{align}
The corrected outer horizon radius satisfies
\begin{equation}\label{eq:mpHorizon}
 r_{h,+}^2=r_+^2-\frac{4mc_1\kappa_5}{3(r_+^2-r_-^2)}+\mathcal O(c_1^2).
\end{equation}
With the definitions in Appendix~\ref{app:mpFunctions}, the metric corrections are
\begin{align}
 \Sigma_1&=\frac43\bigl(w-\frac{3(2r^2-\Sigma)}{\Sigma}X
 +\frac{\lambda}{2m}(2\Sigma-2r^2-a^2-b^2)\bigr),\label{eq:mpSigma}\\
 H_{11}&=\frac43\Bigl(2(\Sigma-2m)w
 +6\bigl(a^2+b^2-\frac{2m(\Sigma-r^2)}{\Sigma}\bigr)X
 -(m+2\Sigma-2r^2-a^2-b^2)\lambda\notag\\
 &\qquad{}+3m\bigl(\frac{a^2+b^2+2r^2}{\Sigma}
 +\frac{6m(\Sigma-r^2)}{\Sigma^2}-3-\frac{a^2+b^2}{r_+^2}\bigr)\Bigr),\label{eq:mpH11}\\
 H_{12}&=\frac43\Bigl(2\bigl(\frac{3m(\Sigma-r^2)}{\Sigma}-a^2-b^2\bigr)u
 +2(\Sigma-r^2)v-Y\Bigr),\label{eq:mpH12}\\
 H_{13}&=8ab\Bigl(\bigl(\frac{a^2+b^2}{2}-\frac{m(\Sigma-r^2)}{\Sigma}\bigr)g
 +\frac{m}{\Sigma^2}-\frac{(m+3r_+^2-r_-^2)(\Sigma-r^2)}{2r_+^4\Sigma}\Bigr),\label{eq:mpH13}\\
 H_{22}&=\frac{4(2r^2-\Sigma)}{\Sigma}u+\frac{4\lambda}{3m},\qquad H_{23}=0,\label{eq:mpH22}\\
 H_{33}&=-H_{22}+\frac83\bigl(\frac{(\Sigma-4r^2)v+Y-\lambda-(a^2+b^2)u}{\Sigma}
 -\frac{6m}{\Sigma^2}\bigr).\label{eq:mpH33}
\end{align}

\subsection{Parameters and auxiliary functions}\label{app:mpFunctions}

For the uncorrected solution, the outer and inner horizon radii
$r_+$ and $r_-$ satisfy
\begin{equation}\label{eq:mpRoots}
 2m=r_+^2+r_-^2+a^2+b^2,\qquad r_-^2=\frac{a^2b^2}{r_+^2},\qquad
 \Delta=(r^2-r_+^2)(r^2-r_-^2).
\end{equation}
At $q=0$ only the combinations $\lambda=\kappa_3-3m/r_+^2$ and $\kappa_5$ of the
constants in Appendix~\ref{app:constants} enter the Myers-Perry solution. They are
\begin{align}
 \lambda&=\frac{(r_+^2-r_-^2)(m+r_+^2-r_-^2)}{mr_+^2}
  -\frac{2(a^2+b^2)}{r_+^2},\label{eq:mpLambda}\\
 \kappa_5&=5+\frac{2m}{r_+^2}-\frac{4r_-^2}{m}
 -\frac{a^2+b^2}{m}\bigl(\lambda+\frac{2(m+a^2+b^2)}{r_+^2}\bigr)\notag\\
 &\quad{}-\frac{(a^2-b^2)^2}{2m^2}\bigl(\lambda+\frac{3m}{r_+^2}\bigr).\label{eq:mpKappa}
\end{align}
The dependence on the polar coordinate enters the scalar functions through
\begin{equation}\label{eq:mpSigmaDef}
 \Sigma=r^2+a^2x^2+b^2(1-x^2).
\end{equation}
At $q=0$, the arguments in \eqn{eq:ND} and the kernel in
\eqn{eq:Kernel} reduce to
\begin{align}
 \mathcal N&=mr^2+\frac12(r_+^2-r_-^2)\Sigma,\qquad
 \chi=\mathcal N-(r^2-r_-^2)(r_+^2+\Sigma-r^2),\label{eq:mpN}\\
 \mathcal D&=\mathcal N^2-2mr_+^2\Sigma(r^2-r_-^2)
 =\chi^2+(a^2-b^2)^2x^2(1-x^2)\Delta,\label{eq:mpD}\\
 \mathcal K&=\frac{(\mathcal N^2-\mathcal D)^2}{\mathcal D^{5/2}}
 \operatorname{arctanh}\Bigl(\frac{\sqrt{\mathcal D}}{\mathcal N}\Bigr)
 +\frac{\mathcal N(5\mathcal D-3\mathcal N^2)}{3\mathcal D^2}.
 \label{eq:mpKernel}
\end{align}
The second form of $\mathcal D$ shows that it is nonnegative outside
the horizon. 

The kernel in \eqn{eq:mpKernel} enters the metric through two functions,
\begin{align}
 f&=\frac{2r_+^2+\Sigma-r^2}{2r_+^4}
 +\frac{m\left[(3\chi^2-\mathcal D)\mathcal K+\frac83\mathcal N-4\chi\right]}
 {4r_+^4(r^2-r_-^2)^2},\label{eq:mpF}\\
 g&=\frac{1}{\Sigma}\bigl(f+\frac{2r_+^2+\Sigma-r^2}{2r_+^4}
 -\frac{m(r^2-r_+^2)(2-3\chi\mathcal K)}
 {4r_+^4(r^2-r_-^2)}\bigr).\label{eq:mpG}
\end{align}
The identity in \eqn{eq:mpD} reduces the remaining functions to the algebraic combinations
\begin{align}
 u&=\frac{2r^2-\Sigma}{\Sigma}f+(\Sigma-r^2)\bigl(g-\frac{1}{2r_+^4}\bigr),\label{eq:mpU}\\
 v&=\frac{m-a^2-b^2}{\Sigma}f+\frac{a^2+b^2}{2}g+\frac1{r_+^2}-u,\label{eq:mpV}\\
 w&=\frac{a^2+b^2}{2}\bigl(u-\frac{1}{r_+^2}\bigr)
 +(\Sigma-r^2)\bigl(v-\frac{1}{\Sigma}\bigr)
 -a^2b^2g+\frac{m(4\Sigma-r^2)}{\Sigma^2},\label{eq:mpW}\\
 X&=\frac{a^2+b^2}{2}u-(\Sigma-r^2)(u+v),\label{eq:mpX}\\
 Y&=2a^2b^2g-\frac{2(a^2+b^2)}{r_+^2}
 +\frac{2(\Sigma-r^2)(\Sigma+2m)}{\Sigma^2}.\label{eq:mpY}
\end{align}

\subsection{Induced gauge field at zero electric charge}
\label{app:mpGauge}

An interesting feature of the corrected CCLP solution arises in the
zero-charge limit. Setting $q=0$ gives $Q=0$ and eliminates the
two-derivative gauge potential. However, the mixed gauge-gravitational
Chern-Simons term~\cite{Hanaki:2006pj} in \eqn{eq:L4} sources the
Maxwell equation even in the absence of a background electromagnetic
field. As a result, the rotation of the black hole induces a
nontrivial gauge field at first order in $c_1$.

Taking the $q=0$ limit of \eqn{eq:gauge}, we obtain the following result  in the gauge
$A_t(\infty)=0$
\begin{equation}\label{eq:mpGauge}
	A=-\frac{4c_1}{\sqrt3\,\Sigma}
	\left[
	4ab\left(X+\frac{m}{2\Sigma}\right)
	\frac{\dd t-\omega}{\Sigma}
	-2ab\,u\,\omega
	+\left(Y-\lambda-\frac{4m}{\Sigma}\right)\nu
	\right].
\end{equation}
At spatial infinity, the time component of the gauge potential behaves as
\[
A_t=
\frac{8abc_1(a^2-b^2)(2x^2-1)}
{\sqrt{3}\,r_+^2r^4}
+\mathcal O(r^{-6}).
\tag{B.26}
\]
Although the field strength is nonvanishing, the electric potential
falls off as $A_t=\mathcal O(r^{-4})$ at spatial infinity,
consistently with the vanishing electric charge.
A related effect was observed in the near-horizon geometry of
extremal rotating AdS$_5$ black holes at vanishing chemical
potential~\cite{Cano:2024tcr}.

In the full supergravity theory, the induced gauge field is of
order $c_1$, and its backreaction on the metric begins at order
$c_1^2$. Thus, at first order in $c_1$, the metric correction
arises entirely from the Weyl-squared term. Since the uncorrected
Myers-Perry background is Ricci-flat, the Weyl-squared and
Gauss-Bonnet terms yield the same first-order correction to the
metric equations. The resulting metric therefore also describes
a rotating black hole in vacuum EGB gravity, where no gauge
field is present.

\phantomsection
\addcontentsline{toc}{section}{\refname}
\bibliographystyle{JHEP-blue}
\bibliography{ref}
\end{document}